\documentclass[aps,prd,reprint,superscriptaddress,nofootinbib,longbibliography]{revtex4-2}
\usepackage[utf8]{inputenc}
\usepackage{amsmath,amssymb,graphicx}
\usepackage[colorlinks=true,linkcolor=blue,citecolor=blue,urlcolor=blue]{hyperref}
\hypersetup{pdftitle={Regularity, Hawking radiation and images of Lorentzian-Euclidean black holes},pdfauthor={Salvatore Capozziello, Antonio Junior Iovino}}

\newcommand{\e}{\varepsilon_\rho}

\begin{document}

\title{Lorentzian-Euclidean Black Holes: Regularity, Hawking Radiation and Imaging}

\author{Salvatore Capozziello}
\email{capozziello@na.infn.it}
\affiliation{Dipartimento di Fisica ``Ettore Pancini'', Complesso Universitario di Monte S. Angelo, Universit\`a degli Studi di Napoli ``Federico II'', Via Cinthia Edificio 6, 80126 Napoli, Italy}
\affiliation{Istituto Nazionale di Fisica Nucleare, Sezione di Napoli, Complesso Universitario di Monte S. Angelo, Via Cinthia Edificio 6, 80126 Napoli, Italy}
\affiliation{Scuola Superiore Meridionale, Largo San Marcellino 10, 80138 Napoli, Italy.}

\author{Antonio Junior Iovino}
\email{ai2869@nyu.edu}
\affiliation{Center for Astrophysics and Space Science (CASS), New York University Abu Dhabi, Abu Dhabi, United Arab Emirates.}

\begin{abstract}
We study the regularity, the Hawking radiation and the imaging of Lorentzian-Euclidean black holes, in which the metric changes signature at the horizon and time is imaginary and not periodic in the Euclidean region. We show that, as a consequence, the horizon is regular only if it is degenerate and carries vacuum-like matter. If, as in gravastars, a phase transition produces a thin layer of such matter and keeps the horizon regular, the black holes have zero temperature at any mass and stop radiating shortly after they form. At the same mass, their photon ring stays close to the Schwarzschild one while the inner shadow shrinks with the mass of the layer, a pattern that spin, charge and regular cores do not reproduce.
\end{abstract}

\maketitle

\section{Introduction}
\label{sec:intro}

The singularity theorems~\cite{Penrose:1964wq,Hawking:1970zqf} imply that, in general relativity and for matter that satisfies the null energy condition, some geodesics are incomplete once a trapped surface forms, a property that is usually associated with a curvature singularity inside the black hole. Several proposals avoid this singularity with a regular core, such as the Bardeen, Dymnikova and Hayward metrics~\cite{Ayon-Beato:2000mjt,Dymnikova:1992ux,Dymnikova:2001fb,Hayward:2005gi}, the black holes sourced by nonlinear electrodynamics~\cite{Ayon-Beato:1998hmi,Bronnikov:2000vy,Fan:2016hvf}, those improved with the renormalization group~\cite{Bonanno:2000ep,Bonanno:2006eu} or inspired by non-commutative geometry~\cite{Nicolini:2005vd}, and other constructions~\cite{Frolov:2016pav,Simpson:2018tsi,Bonanno:2020fgp, Capozziello:2025ycu}. We refer to Refs.~\cite{Ansoldi:2008jw,Lan:2023cvz} for reviews and to Refs.~\cite{Poisson:1990eh,Carballo-Rubio:2018pmi} for the instabilities of their inner horizons. In these models, a black hole much heavier than the scale of the core radiates at the Hawking temperature~\cite{Hawking:1975vcx}, which drops to zero only when the outer and the inner horizons merge, at a mass fixed by the scale of the core. At this point the evaporation stops and leaves a cold remnant~\cite{Bonanno:2000ep,Bonanno:2006eu,Nicolini:2005vd,Chen:2014jwq}.

The end point of the evaporation is especially relevant for primordial black holes, since their Hawking emission sets some of the most stringent constraints on their abundance~\cite{Carr:2009jm,Carr:2020gox,Carr:2026hot}. These constraints change if the evaporation leaves a remnant~\cite{MacGibbon:1987my,Chen:2014jwq} or slows down, as in the memory burden effect, which sets in after the black hole has lost a sizable fraction of its mass~\cite{Dvali:2018xpy,Dvali:2020wft}. In both cases, primordial black holes light enough to have evaporated by now could contribute to the dark matter, as remnants or as slowly evaporating objects~\cite{MacGibbon:1987my,Alexandre:2024nuo,Thoss:2024hsr}.

Black holes can now also be imaged~\cite{EventHorizonTelescope:2019dse,EventHorizonTelescope:2022wkp}, and their images constrain deviations from the Kerr metric~\cite{EventHorizonTelescope:2020qrl,EventHorizonTelescope:2021dqv,EventHorizonTelescope:2022xqj,Vagnozzi:2022moj}, including regular black holes, whose images have been studied in detail~\cite{Abdujabbarov:2016hnw,Held:2019xde,Eichhorn:2021etc}; see Refs.~\cite{Perlick:2021aok,Cunha:2018acu} for reviews. Two features of the image probe different regions of the geometry. The first one is the photon ring~\cite{Gralla:2019xty,Johnson:2019ljv,Gralla:2019drh}, whose asymptotic shape is fixed by the unstable photon orbits, and the second one is the inner shadow~\cite{Dokuchaev:2018kzk,Chael:2021rjo}, namely the dark region bounded by the direct image of the equatorial horizon. Both features are targets of the next generation of interferometers, on the ground and in space~\cite{Johnson:2023ynn,Johnson:2024ttr}.

Lorentzian-Euclidean (LE) black holes~\cite{Capozziello:2024ucm,DeBianchi:2025bgn,Capozziello:2025wwl,Battista:2026nsx} approach the problem of the singularity in a different way. In these spacetimes, the metric changes signature at the horizon, beyond which the signature becomes ultrahyperbolic, i.e. $(-,-,+,+)$, and the $(t,r)$ section is Euclidean, so that time becomes imaginary. Causal geodesics are argued not to cross the horizon, which keeps the singularity at $r=0$ out of their reach, a property interpreted as {\it atemporality}~\cite{DeBianchi:2025bgn}. Signature change has a long history in quantum cosmology~\cite{Hartle:1983ai,Gibbons:1990ns} and in classical general relativity~\cite{Ellis:1991st,Hayward:1992zp,Kriele:1994ci,Hellaby:1997qm}. It has been studied for quantum fields~\cite{Dray:1991zz}, and it appears in effective models of loop quantum gravity~\cite{Bojowald:2016itl,Bojowald:2018xxu}. LE black holes have been analyzed in several works~\cite{Bartolo:2025cfp,Bahn:2025ixl,Wang:2026jvo,Milani:2026epn,P:2026lcz}, and Ref.~\cite{Zhang:2026zks} argued that regularity at a signature-changing boundary inside black holes requires de Sitter cores. Since the metric is degenerate on the horizon, the sign function in $g_{tt}$ is smoothed over a width $\sqrt\rho$, and the curvature is defined in the limit $\rho\to0$ through a distributional prescription~\cite{Capozziello:2024ucm,Battista:2026nsx}, whereas the image of the black hole has been computed at finite $\rho$~\cite{Battista:2026nsx}. This raises the question of whether a finite $\rho$ can give a regular horizon, and of what such a horizon would imply for the Hawking radiation and for the imaging  of the black hole.

In this paper, we go beyond the distributional treatment of the horizon discussed in Refs.~\cite{Capozziello:2024ucm,Battista:2026nsx} and require the horizon of LE black holes to be regular at finite $\rho$. By this, we mean that the curvature stays bounded on both sides of the horizon, also in the frame of radially falling observers, and that the $(t,r)$ section has no conical point there, so that no distributional prescription is needed. Since time is imaginary and not periodic in the Euclidean region, this requirement constrains the geometry of the horizon, and  determines the kind of matter that a regular horizon needs. We then follow the consequences of this matter for the evaporation, by computing the Hawking flux of a black hole formed in a collapse, and for the image, by comparing the photon ring and the inner shadow with those of Kerr and of regular black holes, also at finite inclination.

We find that, if the radial null energy condition holds outside the horizon, a finite $\rho$ gives a regular horizon only as the width of a layer of matter in $g_{rr}$, with the exact sign in $g_{tt}$. The layer recalls the structure of gravastars, where a phase transition close to the would-be horizon produces a vacuum condensate~\cite{Mazur:2001fv,Mazur:2004fk,Chapline:2000en,Visser:2003ge,Cattoen:2005he,Chirenti:2007mk,Mottola:2023jxl}, and our working assumption is that a phase transition of this kind produces the layer and keeps the horizon regular. The resulting black holes have zero temperature at any mass and stop radiating soon after they form. At the same mass, their photon ring keeps its Schwarzschild size while the inner shadow shrinks with the mass of the layer, a pattern that spin, charge and regular cores do not reproduce. At finite inclination, the image also distinguishes the layer from the Kerr black hole with the same ratio of the two sizes, since this Kerr black hole displaces its photon ring sideways with respect to its inner shadow.

The paper is organized as follows. In Sec.~\ref{sec:reg}, we derive the conditions for a regular LE horizon on the Euclidean and on the Lorentzian side, together with the matter that they require on the horizon. Section~\ref{sec:layer} is devoted to the simplest regular configuration, a thin layer of vacuum-like matter, to its energy conditions and to the working assumption on its origin. In Sec.~\ref{sec:evap}, we compute the Hawking flux after a collapse and show that it switches off, while in Sec.~\ref{sec:image} we compute the image of the black hole and compare it with those of Kerr and of regular black holes. We draw our conclusions in Sec.~\ref{sec:concl}. In Appendix~\ref{app:nogo} we show that a smooth sign function in $g_{tt}$ leaves the horizon singular, and in Appendix~\ref{app:ray} we describe the computation of the images and the comparison models.

We adopt units with $G=c=\hbar=1$, we denote by $\rho_E$, $p_r$ and $p_t$ the energy density and the radial and tangential pressures, respectively, and we keep $\rho$ for the width parameter, as in Refs.~\cite{Capozziello:2024ucm,Battista:2026nsx}.

\section{Regularity requires a degenerate horizon}
\label{sec:reg}

In this section, we derive the conditions under which a static and spherically symmetric horizon, across which the metric changes signature, is regular. Let us first set up the geometry and its curvature, and then consider the Euclidean and the Lorentzian side in turn, together with the matter that the two sides require on the horizon.

\subsection{Setup and curvature}
\label{sec:setup}
We write the metric as
\begin{equation}
ds^2=-A(r)\,dt^2+\frac{dr^2}{B(r)}+r^2d\Omega^2 ,
\label{eq:metric}
\end{equation}
where $A\ge0$ on both sides of the horizon $r_h$, $B$ changes sign there and $d\Omega^2$ is the metric of the unit sphere. This class includes the LE metric of Refs.~\cite{Capozziello:2024ucm,DeBianchi:2025bgn,Capozziello:2025wwl}, which has $A=\varepsilon f$ and $B=f$, with $f=1-2M/r$ and $\varepsilon=\mathrm{sign}\,f$. For $r<r_h$ the signature is $(-,-,+,+)$, and the $(t,r)$ section has the negative-definite metric $-(A\,dt^2+dr^2/|B|)$. We call the horizon regular if the curvature stays bounded as $r\to r_h$ from both sides, in the static frame and in the frame of radially falling observers, and if the $(t,r)$ section has no conical or branch point there. Notice that this criterion only involves the limits from the two sides, and that it does not prescribe how matter and fields cross the horizon, a point to which we come back in Sec.~\ref{sec:concl}.

In the static orthonormal frame, the independent components of the Riemann tensor are given, up to sign, by
\begin{equation}
\begin{aligned}
K_1&=\frac{BA''}{2A}-\frac{BA'^2}{4A^2}+\frac{A'B'}{4A},\qquad K_2=\frac{BA'}{2rA},\\
K_3&=-\frac{B'}{2r},\qquad K_4=\frac{1-B}{r^2},
\end{aligned}
\label{eq:K}
\end{equation}
where a prime denotes a derivative with respect to $r$, and $K_1$, $K_2$, $K_3$ and $K_4$ are the curvatures of the $(t,r)$ plane, of the two mixed planes and of the sphere, respectively. The mixed components of the Einstein tensor then read
\begin{equation}
\begin{aligned}
&G^t{}_t=-2K_3-K_4,\qquad G^r{}_r=2K_2-K_4,\\
&G^\theta{}_\theta=G^\phi{}_\phi=K_1+K_2-K_3,
\end{aligned}
\label{eq:Gen}
\end{equation}
and the Kretschmann scalar is $\mathcal K=4K_1^2+8K_2^2+8K_3^2+4K_4^2\ge4K_1^2$. Notice that these expressions depend on $A$ only through $A'/A$ and $A''/A$, so that they do not change under $A\to-A$, and the same formulas hold on both sides of an LE horizon, as we checked with a symbolic computation for arbitrary $A(r)$ and $B(r)$.

The curvature measured by radially falling observers follows from a boost of rapidity $\chi$ in the $(\hat t,\hat r)$ plane, which leaves $K_1$ and $K_4$ unchanged and gives
\begin{equation}
\begin{aligned}
R_{\hat0\hat\theta\hat0\hat\theta}&=K_2+\sinh^2\chi\,(K_2+K_3),\\
R_{\hat0\hat0}&=R_{\hat t\hat t}+\sinh^2\chi\,(R_{\hat t\hat t}+R_{\hat r\hat r}),
\end{aligned}
\label{eq:boost}
\end{equation}
where $\hat t$, $\hat r$ and $\hat\theta$ label the static orthonormal frame, $\hat0$ labels the time direction of the boosted frame, and $K_2+K_3=(B/2r)(A'/A-B'/B)=4\pi(\rho_E+p_r)$ and $R_{\hat t\hat t}+R_{\hat r\hat r}=8\pi(\rho_E+p_r)$. For a radial geodesic with Killing energy $E=A\dot t$, where the dot denotes a derivative with respect to proper time, or to the affine parameter for light, the boost from the static frame has $\sinh^2\chi=E^2/A-1$. Consequently, the curvature measured in free fall contains the term $(E^2/A-1)\,4\pi(\rho_E+p_r)$, which vanishes identically when $A=B$. Close to the horizon, where $A\to0$, the curvature seen by radially falling observers is therefore controlled by $(E^2/A)(\rho_E+p_r)$, which is also the quantity that enters the energy density that they measure~\cite{Wang:2026jvo}.

\subsection{The Euclidean side}
\label{sec:eucl}

Let us first consider the LE metric with the exact sign. Setting $\ell^2=8M(2M-r)$ for $r<2M$, to first order in $\ell$ its $(t,r)$ section takes the form
\begin{equation}
-|f|\,dt^2-\frac{dr^2}{|f|}=-\left[d\ell^2+\ell^2\,d\!\left(\frac{t}{4M}\right)^{\!2}\,\right],
\label{eq:coneS}
\end{equation}
which describes a cone with its tip at $r=2M$ and angular variable $t/4M$. Up to the overall sign, this is the Euclidean section of Schwarzschild close to $r=2M$, in which time is imaginary and which is smooth only if $t$ is periodic with period $8\pi M$, the condition that fixes the Hawking temperature~\cite{Gibbons:1976ue}. In the LE spacetime time is also imaginary in the Euclidean region~\cite{Capozziello:2024ucm,DeBianchi:2025bgn,Capozziello:2025wwl}, but it is not periodic. Indeed, $t$ is the same coordinate on both sides of the horizon, namely the time of static observers outside, and a period $8\pi M$ would turn their worldlines into closed timelike curves. As a consequence, the angle $t/4M$ ranges over the whole real line, and the horizon is a branch point of the $(t,r)$ section, with infinite total angle, where the distributional terms of Ref.~\cite{Capozziello:2024ucm} are located.

The same argument applies close to any non-degenerate horizon, where $A$ and $B$ have simple zeros. The proper distance from the horizon along $t=\mathrm{const}$, $\ell=\int dr/\sqrt{|B|}$, is then finite, and the $(t,r)$ section becomes
\begin{equation}
-\left(d\ell^2+\kappa_s^2\,\ell^2\,dt^2\right),
\label{eq:cone}
\end{equation}
where $\kappa_s$ is the surface gravity, that is, a cone with angular variable $\kappa_s t$. The tip disappears for any range of $t$ only if $\int dr/\sqrt{|B|}$ diverges at $r_h$, so that the horizon lies at infinite proper distance along $t=\mathrm{const}$. For bounded curvature this happens if and only if $\kappa_s=0$~\cite{Medved:2004ih}, and for a zero of $B$ of order $n$ the integral diverges for $n\ge2$. This is what happens in the Euclidean section of extremal black holes, which is regular for any period of the Euclidean time~\cite{Hawking:1994ii,Teitelboim:1994az}. We conclude that a regular LE horizon is degenerate. We stress that radial geodesics still reach it at finite affine parameter, as for the original LE metric~\cite{Bartolo:2025cfp}, since for $A=B$ they obey $\dot r^2=E^2-\delta B$, with $\delta=0$ for light and $\delta=1$ for massive particles, a point to which we come back in Sec.~\ref{sec:concl}.

\subsection{The Lorentzian side}
\label{sec:lor}

On the Lorentzian side, let us expand $A\simeq a_0|x|^j$ and $B\simeq b_0\,x|x|^{n-1}$ close to the horizon, where $x=r-r_h$, $a_0,b_0>0$, and $j$ and $n$ are real exponents. Eqs.~\eqref{eq:K} then give
\begin{equation}
\begin{aligned}
&K_1\simeq\frac{b_0}4\,j(j+n-2)\,|x|^{n-2},\qquad K_2,\,K_3\propto|x|^{n-1},\\
&\kappa_s^2=\frac{BA'^2}{4A}\propto|x|^{j+n-2},
\end{aligned}
\label{eq:powers}
\end{equation}
so that the static-frame curvature is bounded if and only if $n\ge2$, or $j+n=2$ with $n\ge1$. The second case has a finite $\kappa_s$ and hence describes a non-degenerate horizon, with $j=n=1$ as the usual example, which is excluded by the Euclidean side (Sec.~\ref{sec:eucl}). Only the first case remains, in which the horizon is degenerate.

For $x>0$ one has $K_2+K_3=(b_0/2r)(j-n)\,x^{n-1}$, so that the free-fall term $(E^2/A)(K_2+K_3)$ behaves like $(j-n)\,x^{n-j-1}$ and, for $j\neq n$, it is bounded only if $n\ge j+1$. On the other hand, the radial null energy condition outside the horizon, $\rho_E+p_r=(B/8\pi r)(A'/A-B'/B)\ge0$, requires $j\ge n$. Both conditions hold only for $j=n$, that is, for $A/B$ tending to a constant. Writing $A=|B|e^{2\Phi}$, the free-fall term becomes $\pm(E^2e^{-2\Phi}/r)\,\Phi'$, so that $\Phi'$ has to be bounded and the sign in $g_{tt}$ has to be exact. Furthermore, if $B$ is smooth and changes sign with $n\ge2$, its zero has odd order, hence at least three, while a non-smooth $B$ such as $b_0\,x|x|$ would give a bounded but discontinuous curvature.

Without the radial null energy condition, other cases are possible. For instance, $(j,n)=(2,3)$, that is, a smooth $g_{tt}=-a_0\,x^2$ without any sign function together with a triple zero of $B$, has bounded curvature in both frames and $\kappa_s=0$, at the price of $\rho_E+p_r<0$ outside the horizon. The smooth sign function of Refs.~\cite{Capozziello:2024ucm,Battista:2026nsx}, instead, goes to zero like $|x|^p$ on the horizon, with $p=1/(2\kappa+1)$ and $\kappa\ge1$ an integer, and gives $(j,n)=(1+p,1)$, with $K_1\propto|x|^{-1}$ and a free-fall term $\propto|x|^{-1-p}$. In other words, smoothing the sign function in $g_{tt}$ leaves the curvature unbounded on the horizon for every $\rho>0$, in the frame of radially falling observers for any $B$ and also in the static frame for $B=f$, as we show in Appendix~\ref{app:nogo} and as also found in $2+1$ dimensions~\cite{Milani:2026epn}. Within power-law behaviors, with a smooth $B$ and the radial null energy condition, only the exact sign with a zero of odd order at least three is regular on both sides of the horizon.

\subsection{Matter on a degenerate horizon}
\label{sec:matter}

Let us now determine the matter that a degenerate horizon requires. For simplicity, we take $\Phi=0$, which gives $A=B\equiv h=1-2m(r)/r$ outside the horizon, where $m(r)$ is the mass function and $\rho_E=m'/(4\pi r^2)$. The surface gravity is then given by
\begin{equation}
\kappa_s=\frac{1-8\pi r_h^2\,\rho_E(r_h)}{2r_h},
\label{eq:kappa}
\end{equation}
in agreement with the general formula of Ref.~\cite{Visser:1992qh}, and a nonzero $\Phi$, with $\Phi\to0$ at infinity, only multiplies it by $e^{\Phi(r_h)}$. A degenerate horizon thus needs $\rho_E(r_h)=1/(8\pi r_h^2)$. Since $\rho_E+p_r=0$ on a regular horizon~\cite{Medved:2004ih}, the stress tensor there has $T^t{}_t=T^r{}_r=-1/(8\pi r_h^2)$, which is the equation of state of the vacuum in the radial direction. To recover Schwarzschild far away, this matter has to form a layer of finite width around the horizon, and the parameter $\rho$ of Refs.~\cite{Capozziello:2024ucm,Battista:2026nsx} acquires the meaning of the width of this layer. Summarizing, a regular LE horizon is degenerate, with $\rho_E(r_h)=1/(8\pi r_h^2)$ and, if $B$ is smooth, with a zero of $B$ of odd order at least three. If the radial null energy condition holds, the horizon also has the exact sign in $g_{tt}$, independently of how the matter is distributed outside it.

\section{A layer of vacuum-like matter}
\label{sec:layer}

\subsection{Geometry and source}
\label{sec:geom}

\begin{figure}[t]
\centering
\includegraphics[width=\columnwidth]{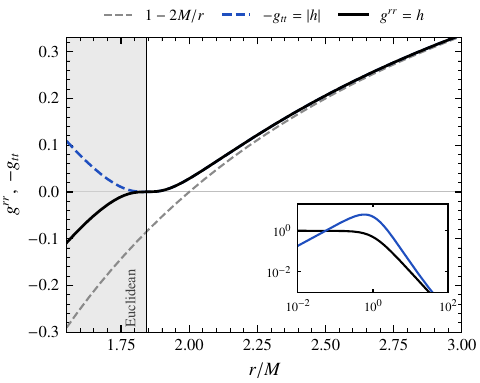}
\caption{Metric functions $g^{rr}=h$ (black) and $-g_{tt}=|h|$ (blue, dashed) for the layer~\eqref{eq:layer} with $\rho/M^2=10^{-2}$, compared with $1-2M/r$ (gray, dashed). The two functions coincide outside the horizon, and the Euclidean region is shaded. Inset, $8\pi r^2\rho_E=-8\pi r^2p_r$ (black) and $8\pi r^2p_t$ (blue) from Eq.~\eqref{eq:source} versus $(r-r_h)/\sqrt\rho$.}
\label{fig:geom}
\end{figure}

The simplest realization of these conditions uses the smooth sign function of Refs.~\cite{Capozziello:2024ucm,Battista:2026nsx} itself. In Schwarzschild one has $(rf)'=1=\varepsilon^2$, and we replace $\varepsilon^2$ in this relation with its smooth version,
\begin{equation}
(rh)'=\e^2(r-r_h),\qquad \e(x)=\frac{x}{\sqrt{x^2+\rho}} ,
\label{eq:defh}
\end{equation}
which is the function of Ref.~\cite{Capozziello:2024ucm} with $\kappa=0$. This value lies outside the range $\kappa\ge1$ required by the distributional prescription of Refs.~\cite{Capozziello:2024ucm,Battista:2026nsx}, which however plays no role here, and we keep the exact sign in $g_{tt}$. With $h(r_h)=0$, Eq.~\eqref{eq:defh} gives
\begin{equation}
\begin{gathered}
ds^2=-|h|\,dt^2+\frac{dr^2}{h}+r^2d\Omega^2,\\
h(r)=\frac{x-\sqrt\rho\,\arctan(x/\sqrt\rho)}{r},
\end{gathered}
\label{eq:layer}
\end{equation}
where $x=r-r_h$ and $r_h=2M-\frac\pi2\sqrt\rho$, and the metric reduces to the LE metric for $\rho\to0$. Close to the horizon $h\simeq x^3/(3\rho r_h)$, a triple zero, so that $\kappa_s=0$ and the Hawking temperature $T=\kappa_s/2\pi$ vanishes for every $\rho>0$. We show $h$ and $|h|$ in Fig.~\ref{fig:geom}.

With $A=|h|$ and $B=h$, Eqs.~\eqref{eq:K} and~\eqref{eq:Gen}, together with the identities $h'=(\e^2-h)/r$ and $h''=(2\e\e'-2h')/r$, give the mixed Einstein tensor
\begin{equation}
G^t{}_t=G^r{}_r=-\frac{1-\e^2}{r^2},\qquad G^\theta{}_\theta=G^\phi{}_\phi=\frac{\e\,\e'}{r},
\label{eq:G}
\end{equation}
which holds on both sides of the horizon. At this stage, a few comments are in order.

$i)$ The flip of sign of $A$ does not appear in the mixed Einstein tensor and $|h|$ is of class $C^2$, so that the curvature components are the same analytic functions of $r$ on both sides and have the same limits at the horizon. No term involving derivatives of the sign of $A$ arises, and no distributional prescription is needed. Since $g_{tt}\to0$ and $g_{rr}\to\infty$ on the horizon, this is a statement about the limits from the two sides, and the usual distributional framework, which assumes a non-degenerate metric, does not apply.

$ii)$ In the static frame one has $K_1=h''/2$, $K_2=-K_3=h'/(2r)$ and $K_4=(1-h)/r^2$, and the Kretschmann scalar reads
\begin{equation}
\mathcal K=h''^2+\frac{4h'^2}{r^2}+\frac{4(1-h)^2}{r^4},
\label{eq:Kreg}
\end{equation}
which is continuous across the horizon, where it equals $4/r_h^4$. For $\rho\ll M^2$, its maximum is of order $1/(\rho\,r_h^2)$ and is reached at a distance of order $\sqrt\rho$ from the horizon, so that even for $\sqrt\rho$ equal to the Planck length the curvature stays far below the Planck curvature, as long as $r_h$ is much larger than the Planck length. Moreover, since $A=B$ outside the horizon, $K_2+K_3=0$ and the free-fall term of Eq.~\eqref{eq:boost} vanishes identically.

$iii)$ Inside the horizon $h<0$ down to $r=0$, where $h\simeq-2m(0)/r$ with $2m(0)=r_h-\sqrt\rho\arctan(r_h/\sqrt\rho)>0$. Hence there is no inner horizon, and the curvature diverges at $r=0$ as in Schwarzschild, inside the Euclidean region.

The corresponding source reads
\begin{equation}
\rho_E=-p_r=\frac{\rho}{8\pi r^2(x^2+\rho)},\qquad p_t=\frac{\rho\,x}{8\pi r(x^2+\rho)^2},
\label{eq:source}
\end{equation}
and describes a layer of width $\sqrt\rho$ and mass $\pi\sqrt\rho/4$, shown in the inset of Fig.~\ref{fig:geom}. For $x\gg\sqrt\rho$, the expansion $\arctan z=\pi/2-1/z+\dots$ gives $h\simeq1-2M/r+\rho/[r(r-r_h)]$, and far away $h\simeq1-2M/r+\rho/r^2$, which is a Reissner-Nordstr\"om tail with $Q^2=\rho$. The exterior is thus Schwarzschild up to corrections of order $\rho/M^2$, which shift the photon sphere and the critical curve at the same order. Notice also that $T^t{}_t=T^r{}_r$ everywhere, so that the stress tensor is invariant under boosts in the $(t,r)$ plane. This is the defining property of the vacuum-like matter of Refs.~\cite{Gliner:1966cgu,Dymnikova:1992ux,Dymnikova:2001fb}, which here is located on the horizon, where it has no tangential stress. We remark that a smooth function in $g^{rr}$ was also used in $2+1$ dimensions in Ref.~\cite{Milani:2026epn}, which finds a degenerate horizon with vanishing surface gravity for any width. In that case $g^{rr}$ has a double zero, and the geometry continues through the throat into a second exterior, without any signature change.

Finally, we stress that the profile~\eqref{eq:layer} is the simplest choice, and that the conditions on the horizon found in Sec.~\ref{sec:matter} do not depend on it. Any mass function with $m(r_h)=r_h/2$, $m'(r_h)=1/2$, $m''(r_h)=0$, $m'''(r_h)<0$, and $m'\ge0$, $m''\le0$ outside the horizon has the same qualitative properties, and a Gaussian profile, for example, has no Reissner-Nordstr\"om tail. On the other hand, replacing $\e^2$ in Eq.~\eqref{eq:defh} with the square of the smooth sign function with $\kappa\ge1$ gives $h\propto x^{1+2/(2\kappa+1)}$, with an exponent smaller than two, and the curvature diverges again, which means that, within this construction, regularity selects $\kappa=0$.

\subsection{Energy conditions}
\label{sec:ec}

Outside the horizon, Eq.~\eqref{eq:source} gives $\rho_E>0$, $\rho_E+p_r=0$, $\rho_E+p_t>0$ and $\rho_E+p_r+2p_t=2p_t\ge0$, so that the null, weak and strong energy conditions hold. The dominant energy condition $p_t\le\rho_E$, instead, reads $\rho-r_hx\ge0$ and holds only for $x\le\rho/r_h$. Indeed, the ratio $p_t/\rho_E=xr/(x^2+\rho)$ grows to about $r_h/(2\sqrt\rho)$ at $x\simeq\sqrt\rho$, as shown in the inset of Fig.~\ref{fig:geom}. This violation does not depend on the profile, as we now show for the class $A=B$, which includes the layer.

In this class, $p_t\le\rho_E$ is equivalent to $2m'+rm''\ge0$, that is, to $(r^2m')'\ge0$. On a degenerate horizon $m'(r_h)=1/2$, and since $r^2m'$ does not decrease, $r^2m'\ge r_h^2/2$ outside the horizon, which gives
\begin{equation}
M-\frac{r_h}{2}=\int_{r_h}^\infty m'\,dr\ge\frac{r_h}{2},
\label{eq:DEC1}
\end{equation}
that is, $r_h\le M$, with equality only for extremal Reissner-Nordstr\"om; see also Ref.~\cite{Khodabakhshi:2022jot} for the same bound under the null and trace energy conditions. Consequently, a degenerate horizon that satisfies the dominant energy condition lies at most at half the Schwarzschild radius, and a degenerate horizon close to $2M$, as the one of the layer, needs $p_t>\rho_E$ somewhere outside it.

\subsection{The analogy with a gravastar}
\label{sec:assumption}

As for what could produce such a layer, let us recall that in gravastars the matter that collapses close to the would-be horizon is assumed to undergo a phase transition into a vacuum condensate, and a de Sitter interior is matched to the Schwarzschild exterior through a thin shell~\cite{Mazur:2001fv,Mazur:2004fk,Mottola:2023jxl}; see also Ref.~\cite{Chapline:2000en}. Versions without thin shells need anisotropic pressures~\cite{Cattoen:2005he}, as in Eq.~\eqref{eq:source}. We take the same working assumption, namely that close to the horizon the collapsing matter condenses into a vacuum-like phase, with the horizon now present and made regular by the condensate. We also assume that the condensate adjusts to the mass of the black hole, so that the horizon stays degenerate when the mass changes. This second assumption is essential, since a passive layer, made of matter with a fixed Lagrangian, such as a magnetic monopole in nonlinear electrodynamics~\cite{Bronnikov:2000vy,Fan:2016hvf}, is degenerate only for one value of the mass, which we call $M_0$. If the mass changes to $M_0+\Delta M$, the horizon moves by an amount of order $(\rho|\Delta M|)^{1/3}$ and becomes a simple zero of $h$, with a surface gravity that grows like $|\Delta M|^{2/3}$, so that it is no longer regular on the Euclidean side. A heavier black hole then radiates down to $M_0$ without crossing it, while a lighter one radiates faster and faster as its mass decreases. Since a black hole formed in a collapse radiates during a short transient, as we show in Sec.~\ref{sec:flux}, with a passive layer it would end up slightly below $M_0$, where the evaporation runs away.

\section{Hawking radiation}
\label{sec:evap}

Since $\kappa_s=0$, the Hawking temperature~\cite{Hawking:1975vcx} vanishes at any mass. A black hole formed in a collapse, however, goes through a transient, and the relevant question is how much it radiates after it forms. In this section, we answer this question in the simplest model of a collapse, and we then discuss how the stress tensor behaves on the horizon.

\subsection{Hawking flux after the collapse}
\label{sec:flux}

We consider an ingoing null shell of mass $M$ at advanced time $v_0$, with flat space inside and the geometry~\eqref{eq:layer} outside, and a massless scalar field in the in vacuum on past null infinity, in the $s$-wave, or two-dimensional, approximation. A ray that comes in at advanced time $v<v_H=v_0-2r_h$ goes through the center, comes out with retarded time $u_{\rm in}=v$ and meets the shell at $r_c=(v_0-v)/2$. Outside the shell the retarded time is $u=t-r_*$, where the tortoise coordinate obeys $dr_*/dr=1/h$, and the continuity of $r$ along the shell gives
\begin{equation}
u=v_0-2r_*(r_c),\qquad r_c=\frac{v_0-v}{2} .
\label{eq:map}
\end{equation}
It follows that $dv/dr_c=-2$ and $du/dr_c=-2/h(r_c)$, that is, $\dot v\equiv dv/du=h(r_c)$, where here and in the rest of this section a dot denotes a derivative with respect to $u$. The energy flux at future null infinity is given by the Schwarzian derivative of the map between advanced and retarded times~\cite{Barcelo:2010pj},
\begin{equation}
\begin{aligned}
F(u)&=\frac{1}{24\pi}\left[\frac32\left(\frac{\ddot v}{\dot v}\right)^2-\frac{\dddot v}{\dot v}\right]=\frac{k^2+2\dot k}{48\pi},\\
k&\equiv-\frac{\ddot v}{\dot v}.
\end{aligned}
\label{eq:Schwarzian}
\end{equation}
Since $dr_c/du=-h/2$, one finds $k=h'(r_c)/2$ and $\dot k=-hh''/4$, so that the flux takes the form
\begin{equation}
F(u)=\frac{h'^2-2hh''}{192\pi}\bigg|_{r=r_c(u)} ,
\label{eq:flux}
\end{equation}
where $r_c(u)$ is the radius at which the ray that reaches future null infinity at retarded time $u$ leaves the shell. For Schwarzschild, $k\to1/4M$ and $F$ tends to $F_H=1/(768\pi M^2)=\pi T_H^2/12$, with $T_H=1/(8\pi M)$, which is what makes the black hole evaporate, and in general $F/F_H=4M^2(h'^2-2hh'')$.

We remark that this is a kinematic model, in which the geometry is prescribed on both sides of the shell and the flux depends only on it, through the map~\eqref{eq:map}. The junction conditions for null shells~\cite{Barrabes:1991ng} then fix the matter on the shell, which has no pressure and a positive surface energy density $m(r)/(4\pi r^2)$, so that the energy of the shell at radius $r$ is $m(r)$. This energy decreases from $M$ to $r_h/2$ as the shell crosses the layer, and the difference is the energy of the layer, which forms behind the shell as it falls.

\begin{figure*}[t]
\centering
\includegraphics[width=\textwidth]{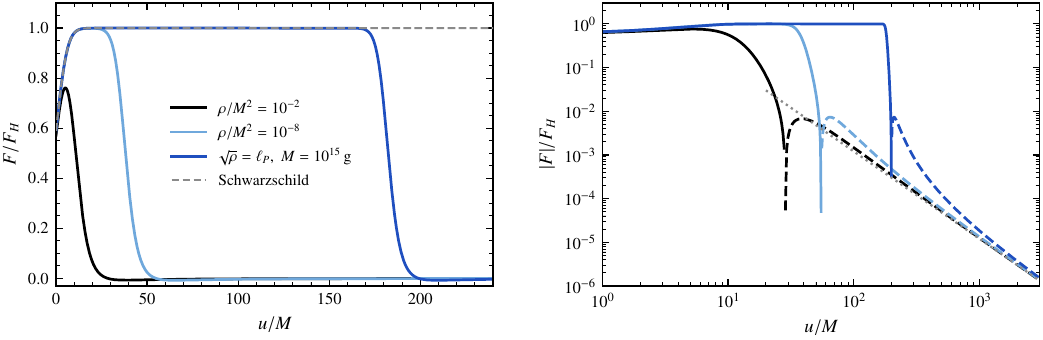}
\caption{Left, Hawking flux at future null infinity after the collapse of a null shell, normalized to $F_H=1/(768\pi M^2)$, versus the retarded time, with $u=0$ for the ray that leaves the shell at $r=3M$, for Schwarzschild (gray, dashed) and for the layer~\eqref{eq:layer} with $\rho/M^2=10^{-2}$ (black), $\rho/M^2=10^{-8}$ (light blue) and Planckian width, $\sqrt\rho=\ell_P$, with $M=10^{15}\,$g (blue). Right, $|F|/F_H$ on logarithmic axes, solid where $F>0$ and dashed where $F<0$, together with the late-time tail of Eq.~\eqref{eq:tail}, $|F|/F_H=12M^2/u^2$ (dotted).}
\label{fig:flux}
\end{figure*}

We show our results in the left panel of Fig.~\ref{fig:flux}, where we set $u=0$ for the ray that leaves the shell at $r=3M$. The flux follows the Schwarzschild one as long as the ray leaves the shell at $r_c-r_h\gg\sqrt\rho$, and it switches off when $r_c-r_h\sim\sqrt\rho$. Since in the Schwarzschild part of the geometry the retarded time grows like $4M\ln[M/(r_c-r_h)]$, the flux switches off at a retarded time of order $4M\ln(2M/\sqrt\rho)$, which is at most a few hundred $M$ even for a layer of Planckian width, for primordial as well as for astrophysical masses. For such thin layers, however, the backreaction on the horizon that we discuss in Sec.~\ref{sec:tuu} becomes important on the same time scale.

\subsection{Late times}
\label{sec:late}

At later times the flux is fixed by the behavior of $h$ close to the horizon. Close to a zero of order $n>1$, where $h\simeq c\,x^n$ with $c$ a constant, the tortoise coordinate is $r_*\simeq-1/[(n-1)c\,x^{n-1}]$, so that at late times $u\simeq2/[(n-1)c\,x_c^{n-1}]$, with $x_c=r_c-r_h$, and $h'^2-2hh''=c^2n(2-n)\,x_c^{2n-2}$. Equation~\eqref{eq:flux} then gives
\begin{equation}
F(u)\simeq-\frac{n(n-2)}{48\pi(n-1)^2u^2} .
\label{eq:Fn}
\end{equation}
This vanishes for $n=2$, as for incipient extremal black holes~\cite{Liberati:2000sq}, while for the triple zero of the layer it gives
\begin{equation}
F(u)\simeq-\frac{1}{64\pi u^2},
\label{eq:tail}
\end{equation}
that is, $F/F_H\simeq-12M^2/u^2$, independently of $c$ and hence of the profile. As shown in the right panel of Fig.~\ref{fig:flux}, after switching off the flux changes sign, reaches a shallow minimum and approaches Eq.~\eqref{eq:tail}, so that the energy radiated after the formation is finite. We remark that the negative sign of Eq.~\eqref{eq:tail} comes from the two-dimensional model, where a double zero would give a vanishing late-time flux, and that the finiteness of the radiated energy does not depend on it.

\subsection{Radiated energy}
\label{sec:pbh}

The energy radiated after $u=0$ can be written as $E_{\rm rad}=F_H\,\Delta u_{\rm eff}$, where
\begin{equation}
\Delta u_{\rm eff}=8M^2\int_{r_h}^{3M}\frac{h'^2-2hh''}{h}\,dr
\label{eq:due}
\end{equation}
is the duration of a thermal phase at the Schwarzschild flux that would radiate the same energy. The integral converges, because the integrand goes like $x$ at the horizon, and for $\rho\ll M^2$ it grows like $4M\ln(2M/\sqrt\rho)$, as the time at which the flux switches off. During the thermal phase the black hole loses mass at the standard rate, and in a time $\Delta t$ it loses a fraction $\Delta t/(3\tau_H)$ of its mass, where $\tau_H$ is its Hawking lifetime. Setting $\Delta t=\Delta u_{\rm eff}$ and taking $\tau_H$ from Eq.~(3.6) of Ref.~\cite{Carr:2009jm}, we find that, neglecting backreaction, for a layer of Planckian width the fraction of the mass radiated after the formation is of order $10^{-30}$ for $M=10^{10}\,$g, and that it is smaller for heavier black holes and for thicker layers. After this transient, under our working assumption, the condensate adjusts to the slightly smaller mass and keeps $T=0$.

These black holes are thus cold from their formation, unlike regular black holes, which reach $T=0$ only at the end of their evaporation~\cite{Bonanno:2000ep,Bonanno:2006eu,Nicolini:2005vd}, and unlike the memory burden effect, in which the evaporation slows down only after the black hole has lost a sizable fraction of its mass~\cite{Dvali:2018xpy,Dvali:2020wft}.

\subsection{Stress tensor at the horizon}
\label{sec:tuu}

In the same model, the outgoing component of the stress tensor is $T_{uu}=[\Gamma(r_c(u))-\Gamma(r)]/(192\pi)$, where $\Gamma\equiv h'^2-2hh''$. This expression reduces to Eq.~\eqref{eq:flux} at infinity, and the other components give vanishing contributions at the horizon. A radially falling observer with Killing energy $E$ and four-velocity $U^a$ has $du/d\tau\simeq2E/h$ close to the horizon, where $\tau$ is the proper time, and the map~\eqref{eq:map} gives, for an observer who reaches the horizon at advanced time $v$,
\begin{equation}
T_{ab}U^aU^b\to\frac{E^2(v-v_0)}{24\pi\rho\,r_h},
\label{eq:Tuu}
\end{equation}
which we also checked numerically. This energy density is finite, because the contribution of the collapse cancels the divergence that the static part of the stress tensor has on a degenerate horizon, as for extremal black holes~\cite{Balbinot:2007kr}, but it grows linearly with the advanced time, and faster for thinner layers, while for Schwarzschild the same quantity stays bounded. In the $s$-wave approximation the four-dimensional energy density is given by Eq.~\eqref{eq:Tuu} divided by $4\pi r_h^2$, and it equals the energy density of the layer on the horizon, $1/(8\pi r_h^2)$, which is the same for all radial observers since $T^t{}_t=T^r{}_r$, for $v-v_0\simeq12\pi\rho\,r_h/(E^2\ell_P^2)$, where $\ell_P$ is the Planck length. For a layer of Planckian width, this advanced time is of the same order as the duration of the transient of Sec.~\ref{sec:flux}, so that the backreaction on the horizon cannot be neglected already during the transient, while for thicker layers it grows like $\rho$ and the fixed background remains a good approximation for much longer. This backreaction is not included in our analysis, and we come back to it in Sec.~\ref{sec:concl}.

\section{A signature in the image}
\label{sec:image}

\subsection{Image of a thin disk}
\label{sec:disk}

Outside the horizon of Eq.~\eqref{eq:layer} one has $-g_{tt}=g^{rr}=h$, so that photons follow the null geodesics of $-h\,dt^2+dr^2/h+r^2d\Omega^2$. We illuminate the black hole with a geometrically and optically thin equatorial disk~\cite{Luminet:1979nyg,Gralla:2020srx}, extended down to the horizon as in Refs.~\cite{Gralla:2019xty,Chael:2021rjo,Battista:2026nsx}. The observed intensity is $I_o=\sum_k\mathcal G^4(r_k)I_e(r_k)$, where the sum runs over the crossings $r_k$ of the disk, $\mathcal G$ is the redshift factor, with $\mathcal G^4=h^2$ for static emitters as in Ref.~\cite{Battista:2026nsx}, and $I_e$ is the emission profile of Refs.~\cite{Gralla:2020srx,Battista:2026nsx}, which we give in Appendix~\ref{app:ray}. As anticipated in Sec.~\ref{sec:intro}, we focus on two features of the image. The first one is the critical curve, namely the asymptotic limit of the photon ring~\cite{Gralla:2019xty,Johnson:2019ljv,Gralla:2019drh}, which for a face-on observer is a circle of radius $b_c=r_{\rm ph}/\sqrt{h(r_{\rm ph})}$, where the radius of the photon sphere $r_{\rm ph}$ solves $2h(r_{\rm ph})=r_{\rm ph}h'(r_{\rm ph})$. The second one is the inner shadow~\cite{Dokuchaev:2018kzk,Chael:2021rjo}, whose geometric edge for a face-on observer at infinity is the impact parameter $b_{\rm in}$ of the ray that reaches the horizon exactly when it first crosses the equatorial plane, determined by
\begin{equation}
\int_0^{1/r_h}\frac{b\,dy}{\sqrt{1-b^2y^2h(1/y)}}=\frac\pi2 ,
\label{eq:bin}
\end{equation}
where $y=1/r$. Every ray with a smaller impact parameter reaches the horizon at finite affine parameter before crossing the disk, so that the inner shadow is as dark as in Schwarzschild.

\begin{figure}[t]
\centering
\includegraphics[width=\columnwidth]{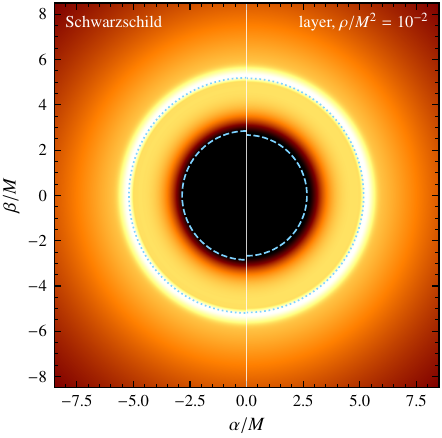}
\caption{Face-on image of a thin disk with the emission profile~\eqref{eq:GLM}, for an observer at infinity, with Schwarzschild on the left and the layer~\eqref{eq:layer} with $\rho/M^2=10^{-2}$ on the right, on the same intensity scale. Dashed and dotted circles mark the geometric edges of the inner shadows and the critical curves.}
\label{fig:image}
\end{figure}

We show the face-on image in Fig.~\ref{fig:image}, with Schwarzschild on the left and the layer on the right. The inner shadow of the layer is smaller than in Schwarzschild, while the rest of the image, including the photon ring, is almost unchanged, and this combination is the imprint of the layer that we discuss in the rest of this section. All our results refer to an observer at infinity, and, as a check of our ray tracing, in Appendix~\ref{app:ray} we place the observer at the finite distance used in Ref.~\cite{Battista:2026nsx} and reproduce the Schwarzschild result given there.

\subsection{Photon ring and inner shadow}
\label{sec:ring}

The two features probe different radii. The critical curve is set by $h$ around $r\simeq3M$, where $h-f=O(\rho/M^2)$, while the inner shadow ends on the horizon, which moves inwards at first order in $\sqrt\rho/M$. The fractional shifts with respect to Schwarzschild at the same mass are therefore related by $\delta b_c/b_c\propto(\delta b_{\rm in}/b_{\rm in})^2$, so that the photon ring keeps its Schwarzschild size while the inner shadow shrinks with the mass of the layer. Spin, charge and regular cores behave differently, because each of them changes the geometry at the photon sphere and at the horizon at the same order in its parameter, so that $\delta b_c/b_c\propto\delta b_{\rm in}/b_{\rm in}$ at small deviations, with a ratio of order unity. Consequently, at equal shrinkage of the inner shadow their photon ring moves more than that of the layer by a factor of order $M/\sqrt\rho$.

\begin{figure}[t]
\centering
\includegraphics[width=\columnwidth]{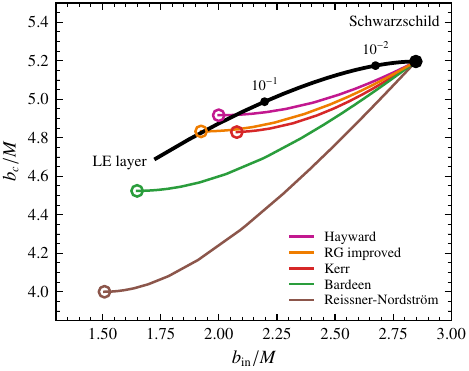}
\caption{Radii of the inner shadow and of the critical curve for a face-on observer at infinity, along one-parameter families that start from Schwarzschild (large black dot): Kerr (spin), Reissner-Nordstr\"om (charge), Bardeen, Hayward and the RG-improved metric of Ref.~\cite{Bonanno:2000ep} (core scale), and the layer~\eqref{eq:layer} (black) with $10^{-9}\le\rho/M^2\le0.3$. Open circles mark the degenerate configurations, the only ones with $T=0$ in the standard families, and the spin $a=0.999M$ for Kerr. Small dots mark the layer with $\rho/M^2=10^{-2}$ and $10^{-1}$.}
\label{fig:hier}
\end{figure}

We show this behavior in Fig.~\ref{fig:hier}, where each family is a curve in the plane of the two radii that starts from Schwarzschild. The layer leaves the Schwarzschild point tangentially to the $b_{\rm in}$ axis, while Kerr, Reissner-Nordstr\"om, the Bardeen and Hayward metrics~\cite{Ayon-Beato:2000mjt,Hayward:2005gi} and the RG-improved metric of Ref.~\cite{Bonanno:2000ep} leave it with a finite slope. For thick layers, beyond $\rho/M^2\simeq10^{-1}$, the curve of the layer crosses those of the Hayward and RG-improved metrics close to their degenerate configurations, and at these crossings the two radii alone do not distinguish the layer from these black holes. We computed the Kerr images with the Mino-time formalism~\cite{Bardeen:1973tla,Mino:2003yg,Gralla:2019ceu}, and we refer to Appendix~\ref{app:ray} for a more detailed discussion of the comparison models. Figure~\ref{fig:hier} also shows that the standard families reach $T=0$ only at their degenerate configurations, which are far from Schwarzschild in both radii, while the layer has $T=0$ along the whole curve. Any thin layer of matter around the horizon would give the same pattern, and in LE black holes, where the layer is required by regularity, the geometric edge of the inner shadow measures its mass.

The apparent edge of the inner shadow depends on the emission and on the dynamic range of the image, all the more for the layer, where the redshift makes the intensity rise more slowly than in Schwarzschild close to the edge. Indeed, close to the edge the crossing radius approaches the horizon linearly in $b-b_{\rm in}$, so that with $\mathcal G^4=h^2$ the intensity grows like $(b-b_{\rm in})^2$ in Schwarzschild and like $(b-b_{\rm in})^6$ for the triple zero. For the emission profile of Fig.~\ref{fig:image}, the apparent inner shadow defined by an intensity threshold therefore shrinks less than the geometric one, and the difference decreases as the threshold is lowered.

\subsection{Finite inclination and prospects}
\label{sec:incl}

\begin{figure}[t]
\centering
\includegraphics[width=\columnwidth]{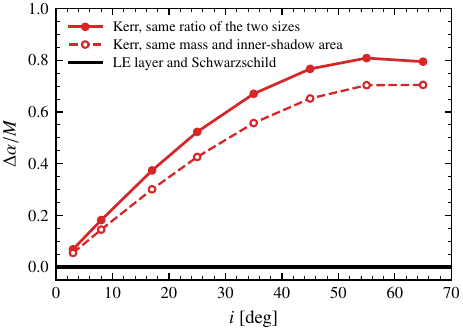}
\caption{Sideways offset between the centroids of the critical curve and of the inner shadow versus the inclination of an observer at infinity, for the Kerr black holes with the same ratio of the area radii of the two features (solid) and with the same mass and the same area of the inner shadow (dashed) as the layer with $\rho/M^2=10^{-2}$. The offset vanishes for the layer and for Schwarzschild (black).}
\label{fig:incl}
\end{figure}

Without an independent measurement of the mass, a face-on image only constrains the ratio $b_{\rm in}/b_c$, which a Kerr black hole of suitable spin and mass reproduces. At finite inclination, however, this Kerr black hole displaces its critical curve sideways with respect to its inner shadow, while the layer keeps both features centered on the same axis, as Schwarzschild. We quantify this effect with the sideways offset $\Delta\alpha$ between the centroids of the critical curve and of the inner shadow, which we show in Fig.~\ref{fig:incl} as a function of the inclination. We consider the Kerr black hole with the same ratio of the area radii of the two features as the layer, and the Kerr black hole with the same mass and the same area of the inner shadow, whose critical curve is moreover smaller than that of the layer. In both cases the offset grows with the inclination and becomes a sizable fraction of $M$, while it vanishes identically for the layer and for Schwarzschild. We refer to Appendix~\ref{app:ray} for the definition of the centroids and for the details of the matching. For Sgr A*, whose mass-to-distance ratio is known from stellar orbits~\cite{Gravity:2019nxk,Do:2019txf,GRAVITY:2021xju}, the comparison at fixed mass of Fig.~\ref{fig:hier} is also possible. Extracting both features from the images of the next generation of interferometers~\cite{Johnson:2023ynn,Johnson:2024ttr} depends on the emission model~\cite{Gralla:2020pra,Chael:2021rjo}, and for a layer of Planckian width the image is indistinguishable from Schwarzschild.

\section{Discussion and Conclusions}
\label{sec:concl}

In this paper, we have studied the regularity, the Hawking radiation and the images of LE black holes. Since time is imaginary and not periodic in the Euclidean region, a regular LE horizon has to be degenerate, and, with the radial null energy condition and for power-law behaviors close to the horizon, the sign in $g_{tt}$ has to be exact, so that a finite $\rho$ can only be the width of a layer of matter in $g_{rr}$. A degenerate horizon needs vacuum-like matter on it, and the simplest configuration is the layer of Eq.~\eqref{eq:layer}, whose curvature is bounded and continuous across the horizon without any distributional prescription. If, as in gravastars, a phase transition produces this matter and the condensate adjusts to the mass, LE black holes have zero temperature at any mass, radiate as Schwarzschild black holes only for a retarded time of order $4M\ln(2M/\sqrt\rho)$ after their formation, losing a negligible fraction of their mass, and then stop.

In their images, at the same mass, the photon ring keeps its Schwarzschild size while the inner shadow shrinks with the mass of the layer, a hierarchy that spin, charge and regular cores do not reproduce. At finite inclination, moreover, the two features stay centered on the same axis, which distinguishes the layer from the Kerr black hole with the same ratio of the two sizes, whose critical curve is displaced sideways with respect to its inner shadow.

Our results rest on assumptions that we have stated along the way, and they leave some questions open, which we plan to address in future work. In particular, the exact sign in $g_{tt}$ follows from regularity together with the radial null energy condition, and the layer violates the dominant energy condition, as any degenerate horizon close to $2M$ with $A=B$ must, by an amount of order $M/\sqrt\rho$ that is smaller for thicker layers, which are also those with a larger imprint on the image. Moreover, the absence of evaporation relies on a condensate that adjusts to the mass of the black hole, since a passive layer would eventually evaporate, as discussed in Sec.~\ref{sec:assumption}, and understanding how a degenerate configuration forms and is maintained is a natural next step.

The stability of the degenerate horizon also deserves further study. The third law of black hole dynamics~\cite{Israel:1986gqz} is not an absolute obstruction~\cite{Kehle:2022uvc}, and the Aretakis instability of degenerate horizons~\cite{Aretakis:2011ha,Lucietti:2012xr} is weaker for zeros of higher order~\cite{Colling:2025dub,Agrawal:2026oka}. In the two-dimensional model used for the flux, the energy density measured by observers who reach the horizon grows linearly with the advanced time at which they reach it, and for layers of Planckian width it becomes comparable to the energy density of the layer on the time scale of the transient, so that it will be interesting to compute its backreaction on the geometry. Furthermore, radial geodesics reach the horizon at finite affine parameter~\cite{Bartolo:2025cfp}, and the exterior also admits an analytic continuation into a Lorentzian trapped region, so that the Euclidean region is part of the definition of the LE framework, which can be completed with a prescription for the matter and the fields that reach the horizon. Finally, since astrophysical black holes rotate, a direct comparison with data requires a rotating version of the layer. This raises new questions, such as where the signature changes, since the horizon and the surface where $g_{tt}$ vanishes no longer coincide, and how the horizon stays degenerate in the presence of spin, which we will address in a forthcoming work.

\begin{acknowledgments}
We thank E. Battista, A. Bonanno, S. De Bianchi, A. De Felice and  D. Malafarina for useful discussions and comments. SC acknowledges the Istituto Nazionale di Fisica Nucleare (INFN) Sez. di Napoli,  Iniziative Specifiche QGSKY and MoonLight-2  and the Istituto Nazionale di Alta Matematica (INdAM), gruppo GNFM, for the support. This paper is based upon work from COST Action CA21136 -- Addressing observational tensions in cosmology with systematics and fundamental physics (CosmoVerse), supported by COST (European Cooperation in Science and Technology). A.J.I.'s research is funded by Tamkeen under the NYU Abu Dhabi Research Institute grant ADHPG-AD457.
\end{acknowledgments}

\appendix

\section{Smoothing the sign function in \texorpdfstring{$g_{tt}$}{gtt}}
\label{app:nogo}

In this appendix, we show that smoothing the sign function in $g_{tt}$ leaves the curvature unbounded on the horizon. Let us take Eq.~\eqref{eq:metric} with $B=f$, where $f(r_h)=0$ and $f'(r_h)>0$, and $A=\varepsilon f$, where $\varepsilon(r)$ is any function that is continuous, positive for $r>r_h$ and zero at $r_h$. First of all, the proper radial distance $\ell=\int_{r_h}^r dr'/\sqrt f$ is finite, and the $(t,r)$ part of the metric takes the form $-N^2dt^2+d\ell^2$, where $N=\sqrt{\varepsilon f}$, so that $K_1=N_{,\ell\ell}/N$. Let us assume that $K_1$ is bounded as $r\to r_h^+$. Then $N_{,\ell\ell}=K_1N$ is bounded as well, and $N_{,\ell}$ has a finite limit $c$ at $\ell=0$. If $c=0$, the linear equation $N_{,\ell\ell}=K_1N$ with $N(0)=N_{,\ell}(0)=0$ gives $N\equiv0$ by uniqueness, which contradicts $N>0$ for $r>r_h$. Hence $c\neq0$ and $N\simeq c\,\ell$, and since $\sqrt f\simeq f'(r_h)\,\ell/2$ one finds $\sqrt\varepsilon\to2c/f'(r_h)\neq0$, which contradicts the assumption that $\varepsilon$ vanishes at $r_h$. Consequently, $K_1$ is unbounded and, since $\mathcal K\ge4K_1^2$, so is the Kretschmann scalar. In other words, if $g_{rr}$ stays $1/f$, any way of sending $g_{tt}$ to zero faster than $f$ makes the curvature unbounded on the horizon.

In the frame of radially falling observers, the curvature is unbounded for any $B$. Indeed, writing $A=\varepsilon|B|$ outside the horizon, with $\varepsilon\to0$ on the horizon, one has $K_2+K_3=(B/2r)\,\varepsilon'/\varepsilon$, and the free-fall term of Eq.~\eqref{eq:boost} contains $(E^2/A)(K_2+K_3)=-(E^2/2r)\,(1/\varepsilon)'$, which is unbounded because $1/\varepsilon$ diverges at the finite radius $r_h$.

\section{Images and comparison models}
\label{app:ray}

In this appendix, we describe the computation of the images, first for the spherical metrics and then for Kerr, together with the comparison models and the quantities shown in Fig.~\ref{fig:incl}.

For a spherical metric of the form $-h\,dt^2+dr^2/h+r^2d\Omega^2$, every ray lies in a plane, and we follow it by integrating the orbit equation $d^2y/d\phi^2=\frac12\,d\mathcal V/dy$, where $\mathcal V(y)=1/b^2-y^2h(1/y)$, $y=1/r$ and $\phi$ is the azimuth in the orbital plane, or we use the quadrature of Eq.~\eqref{eq:bin}. For a face-on observer, the ray crosses the equatorial plane when its azimuth, measured from the direction of the observer, equals $\pi/2+n\pi$, with $n$ a non-negative integer. For an observer at inclination $i$, let us denote by $(\alpha,\beta)=b(\cos\psi,\sin\psi)$ the image point, with $\beta$ along the projection of the axis of the disk. The ray that arrives at this point first crosses the equatorial plane at the azimuth $\phi_1(\psi)\in(0,\pi)$ that solves $\cos i\cos\phi_1+\sin i\sin\psi\sin\phi_1=0$, and the boundary of the inner shadow is the curve $b(\psi)$ along which the ray reaches the horizon exactly at this azimuth. The emission profile is the one of Refs.~\cite{Gralla:2020srx,Battista:2026nsx},
\begin{equation}
I_e(r)=\frac{\exp\left\{-\frac12\left[\gamma+\mathrm{arcsinh}\left(\frac{r-\mu}{\sigma}\right)\right]^2\right\}}{\sqrt{(r-\mu)^2+\sigma^2}},
\label{eq:GLM}
\end{equation}
with $(\gamma,\mu,\sigma)=(-3/2,0,M/2)$. As a check, for an observer at $r=200M$, as in Ref.~\cite{Battista:2026nsx}, we recover the Schwarzschild edge of the inner shadow given there, which is slightly larger than the one for an observer at infinity. We define the apparent edge of the inner shadow as the impact parameter at which the intensity reaches a given fraction of the maximum of the Schwarzschild intensity. For fractions of $10^{-2}$ and $10^{-3}$, the apparent inner shadow of the layer with $\rho/M^2=10^{-2}$ shrinks less than the geometric one, and the difference decreases as the fraction is lowered, as anticipated in Sec.~\ref{sec:ring}.

The comparison families of Fig.~\ref{fig:hier} are the Reissner-Nordstr\"om metric, $f=1-2M/r+Q^2/r^2$, the Bardeen metric, $f=1-2Mr^2/(r^2+g_{\rm B}^2)^{3/2}$~\cite{Ayon-Beato:2000mjt}, the Hayward metric, $f=1-2Mr^2/(r^3+2M\ell_{\rm H}^2)$~\cite{Hayward:2005gi}, and the RG-improved metric $f=1-2Mr^2/[r^3+\tilde\omega(r+9M/2)]$ of Ref.~\cite{Bonanno:2000ep}, all with $g_{tt}g_{rr}=-1$, where $Q$ is the charge and $g_{\rm B}$, $\ell_{\rm H}$ and $\tilde\omega$ set the scale of the core. Their degenerate configurations are at $Q=M$, $g_{\rm B}^2=\ell_{\rm H}^2=16M^2/27$ and $\tilde\omega\simeq0.204M^2$, while for Kerr we stop the family at $a=0.999M$. At small deviations from Schwarzschild, the ratio of the fractional shifts, $(\delta b_{\rm in}/b_{\rm in})/(\delta b_c/b_c)$, tends to a constant of order unity for each of these families, while for the layer it grows like $M/\sqrt\rho$.

For Kerr, we use the Mino time $\lambda$~\cite{Mino:2003yg}, in which the radial and polar motions decouple,
\begin{equation}
\begin{aligned}
\left(\frac{dr}{d\lambda}\right)^2&=\mathcal R(r)=(r^2+a^2-a\xi)^2-\Delta\left[\eta+(\xi-a)^2\right],\\
\left(\frac{d\theta}{d\lambda}\right)^2&=\Theta(\theta)=\eta+a^2\cos^2\theta-\xi^2\cot^2\theta,
\end{aligned}
\label{eq:Mino}
\end{equation}
where $\Delta=r^2-2Mr+a^2$, $a$ is the spin, and $\xi$ and $\eta$ are the constants of motion. They are related to the image coordinates of an observer at inclination $i$ by $\xi=-\alpha\sin i$ and $\eta=\beta^2+(\alpha^2-a^2)\cos^2i$~\cite{Bardeen:1973tla,Gralla:2019ceu}. A ray belongs to the inner shadow if it reaches the horizon $r_+=M+\sqrt{M^2-a^2}$ before its first crossing of $\theta=\pi/2$, that is, if $\int_{r_+}^\infty dr/\sqrt{\mathcal R}$ is smaller than the Mino time to the first equatorial crossing, which we compute as an integral in $\cos\theta$. The critical curve follows from the spherical photon orbits~\cite{Bardeen:1973tla,Gralla:2019drh}, whose constants of motion read
\begin{equation}
\begin{aligned}
\xi&=\frac{r^2(3M-r)-a^2(r+M)}{a(r-M)},\\
\eta&=\frac{r^3\left[4a^2M-r(r-3M)^2\right]}{a^2(r-M)^2},
\end{aligned}
\label{eq:sph}
\end{equation}
as functions of the radius $r$ of the orbit. For a face-on observer $\xi=0$, and the image radius is $b=\sqrt{\eta+a^2}$. The edge of the inner shadow then solves $\int_{r_+}^\infty dr/\sqrt{\mathcal R}=K(a^2/b^2)/b$, where $K(s)=\int_0^{\pi/2}d\theta\,(1-s\sin^2\theta)^{-1/2}$ is the complete elliptic integral of the first kind, and the critical curve is the circle of radius $b_c=(r^2+a^2)/\sqrt\Delta$ at the root of $r^3-3Mr^2+a^2r+Ma^2=0$ between $r_+$ and $3M$. We checked that, for $a=0$, the computation at finite inclination reproduces the spherical one for every $\psi$, and that close to face-on it reproduces the polar one.

Finally, let us define the quantities shown in Fig.~\ref{fig:incl}. For each closed curve in the image plane we compute its area and its centroid, and we define its area radius as the radius of the circle with the same area. The Kerr black hole with the same ratio of the two sizes as the layer is the one whose inner shadow and critical curve have the same ratio of area radii as those of the layer, and its mass is fixed by requiring that its critical curve has the same area radius as that of the layer. The Kerr black hole with the same mass, instead, has the same area of the inner shadow as the layer. In both cases we determine the spin at each inclination by solving the matching condition numerically, and the offset $\Delta\alpha$ is the difference between the $\alpha$ coordinates of the centroids of the critical curve and of the inner shadow. For the layer and for Schwarzschild both centroids lie on the $\beta$ axis, so that $\Delta\alpha=0$.

\bibliography{refs}

\end{document}